\documentclass{ws-procs961x669}            

\usepackage{acronym}

\usepackage{comment}

\acrodef{AIC}{accretion induced collapse}
\acrodef{BH}{black-hole}
\acrodef{EM}{electromagnetic}
\acrodef{GW}{gravitational wave}
\acrodef{GRB}{gamma-ray burst}
\acrodef{LTE}{local-thermodynamic-equilibrium}
\acrodef{ISM}{interstellar medium}
\acrodef{NS}{neutron star}
\acrodef{EOS}{equation of state}
\acrodef{GRMHD}{general-relativistic magnetohydrodynamics}
\acrodef{ISCO}{innermost stable circular orbit}

\begin{document}

\title{Neutron-star merger theory at the end of 2026}

\author{David Radice}

\address{
Institute for Gravitation and the Cosmos,  
The Pennsylvania State University,
PA 16802, USA\\
Department of Physics, 
The Pennsylvania State University,
PA 16802, USA\\
Department of Astronomy \& Astrophysics, 
The Pennsylvania State University,
PA 16802, USA\\
E-mail: david.radice@outlook.com}

\begin{abstract}
  This review, which expands on my talk at the 30$^{\rm th}$ Solvay
  Conference on Physics, focuses on open questions in the theory of
  binary neutron-star and black-hole--neutron-star mergers. I discuss
  whether mergers alone can account for the Galactic $r$-process
  inventory; whether mergers can power long gamma-ray bursts; the state
  of the art in modeling tidal interactions in inspiraling neutron stars;
  which binaries produce bright electromagnetic counterparts; and what
  post-merger gravitational waves can reveal beyond the inspiral. I
  conclude with theory goals for the next decade.
\end{abstract}


\bodymatter

\section{Introduction}\label{sec:intro}
\Ac{NS} mergers, including both binary \ac{NS} and \ac{BH}--\ac{NS}
mergers, are connected to some of the most important open problems in
nuclear and high-energy astrophysics. These include the behavior of
strongly interacting matter in the non-perturbative regimes of QCD, the
site of production of $r$-process elements, and the central engine of
gamma-ray bursts. Nearly ten years after
GW170817~\cite{LIGOScientific:2017ync, Kasen:2017sxr} ushered in the era
of multi-messenger astronomy with \acp{GW}, our understanding of these
systems is still primarily anchored on the observation of GW170817 and of
its \ac{EM} counterparts, GRB
170817A~\cite{LIGOScientific:2017zic, Goldstein:2017mmi,
Savchenko:2017ffs} and AT2017gfo~\cite{Coulter:2017wya, DES:2017kbs,
Valenti:2017ngx, Arcavi:2017xiz, Tanvir:2017pws, Lipunov:2017dwd,
Cowperthwaite:2017dyu, Drout:2017ijr, Kasliwal:2017ngb, Pian:2017gtc,
Smartt:2017fuw, Villar:2017wcc}. The field has nevertheless progressed
substantially in the last ten years, pushed forward by progress in the
theory and simulations, but also by new observations.

On the \ac{GW} side, these include two new binary \ac{NS} candidates,
GW190425~\cite{LIGOScientific:2020aai} and
GW231109\_235456~\cite{Niu:2025nha}, and four more \ac{BH}--\ac{NS}
candidates: GW200105 and GW200115~\cite{LIGOScientific:2021qlt},
GW230518~\cite{LIGOScientific:2025slb}, and
GW230529~\cite{LIGOScientific:2024elc}. The \ac{GW} data shows that there
is significant diversity among binary \ac{NS} progenitors, a fact
confirmed, on the \ac{EM} side, by the diversity of kilonovae
discovered in association with short \acp{GRB}~\cite{Tanvir:2013pia,
Berger:2013wna, Yang:2015pha, Jin:2015txa, Jin:2016pnm, Jin:2019uqr,
Troja:2018ybt, Troja:2019ccb, Lamb:2019lao, Fong:2020cej,
Gompertz:2017mbv, Ascenzi:2018mbh, Rossi:2019fnm, Rastinejad:2021nev,
Sarin:2022wby}.  At the same time, the observation of candidate
kilonovae in association with long \acp{GRB}~\cite{Rastinejad:2024zuk}, such as GRB
211211A~\cite{Rastinejad:2022zbg, Troja:2022yya, Yang:2022qmy,
Gompertz:2022jsg, Mei:2022ncd} and GRB 230307A~\cite{JWST:2023jqa,
Yang:2023mqt, Sun:2023rbr, Gillanders:2023zys}, is challenging our
understanding of gamma-ray bursts. Short \acp{GRB} associated with a
supernova have also been observed~\cite{Ahumada:2021zrl,
Zhang:2021agu}, but these are not inconsistent with the standard
paradigm, as the short-engine-duration tail of
collapsars~\cite{Bromberg:2011wb}.

On the theory side, substantial progress has been made towards the
modeling of matter effects in inspiraling \acp{NS}, beyond the static
tide limit~\cite{Hinderer:2016eia, Pratten:2019sed, Pratten:2021pro,
Gamba:2022mgx, Yu:2022fzw, Abac:2023ujg, Pitre:2023xsr, Pitre:2025qdf,
Kuan:2024jnw, Kwon:2024zyg, Kwon:2025zbc, Markin:2026sdm, Pereira:2025xsi, Miao:2026rie,
Arras:2018fxj, Ripley:2023lsq, HegadeKR:2024slr}.  Simulations
incorporating advanced neutrino-transport
algorithms~\cite{Foucart:2015vpa, Sekiguchi:2015dma, Foucart:2015gaa,
Foucart:2020qjb, Foucart:2021mcb, Radice:2021jtw, Musolino:2023pao,
Schianchi:2023uky, Gieg:2024jxs, Musolino:2024sju, Ng:2024zve,
Daszuta:2026szb, Gieg:2026beb, Ng:2026zrd} and
MHD~\cite{Aguilera-Miret:2020dhz, Palenzuela:2021gdo,
Aguilera-Miret:2023qih, Aguilera-Miret:2024cor, Aguilera-Miret:2025nts,
Kiuchi:2026pgb, Cook:2025frw, Gutierrez:2026ngt} have substantially
improved our ability to model \ac{EM} counterparts and
nucleosynthesis from these events~\cite{Miller:2019dpt,
Fujibayashi:2022ftg, Kiuchi:2022nin, Combi:2023yav, Kiuchi:2023obe,
Lund:2023aqf, Espino:2023dei, Issa:2024sts, Gutierrez:2024pch,
Lund:2025jjo, Kiuchi:2026thl}.

This brief review aims to convey some of this progress, but primarily
focuses on the status and open questions in the field. There are already
a number of excellent reviews on \ac{NS} mergers~\cite{Baiotti:2016qnr,
Shibata:2019wef, Radice:2020ddv, Bernuzzi:2020tgt, Dietrich:2020eud,
Kyutoku:2021icp, Radice:2024gic}, their implications for dense
matter~\cite{Chatziioannou:2020pqz}, their \ac{EM}
counterparts~\cite{Metzger:2019zeh, Nakar:2019fza}, their role in $r$-process
nucleosynthesis~\cite{Thielemann:2017acv, Cowan:2019pkx, Siegel:2022upa},
as well as on the treatment of neutrino transport~\cite{Foucart:2022bth} and magnetic
fields~\cite{Kiuchi:2024lpx} in merger simulations. This article does not
intend to replace them, but rather to bring someone who has already read
them up to date.

The rest of this article is organized as follows. In Sec.~\ref{sec:rprocess}, I
discuss whether \ac{NS} mergers alone can account for all of the
$r$-process, particularly in the light of updates on the merger rate. In
Sec.~\ref{sec:longgrb}, I discuss GRB 211211A and GRB 230307A as possible
merger-driven \acp{GRB}, as well as consequences and alternative models.
In Sec.~\ref{sec:tides}, I discuss matter effects in \ac{NS} mergers, their
use to constrain the \ac{EOS}, and ongoing theory effort to model the
dynamical response of \acp{NS} to tidal perturbations. In
Sec.~\ref{sec:embright}, I discuss the relation between the outcomes of \ac{NS}
mergers and the properties of their \ac{EM} counterparts.  In
Sec.~\ref{sec:postmerger}, I discuss what post-merger \ac{GW} observations could
reveal about dense matter. Finally, in Sec.~\ref{sec:questions}, I
discuss theory and modeling goals for the next decade.

\section{Do we need new r-process sources?}\label{sec:rprocess}
GW170817 and its kilonova, AT2017gfo, established \ac{NS} mergers as the
first (and so far only) confirmed astrophysical site of $r$-process
nucleosynthesis~\cite{Kasen:2017sxr, Pian:2017gtc}.  However, whether
\ac{NS} mergers are the dominant source of these elements remains
uncertain. I cannot possibly do justice to the rich literature debating
this question in the allotted space, so I refer the reader to
Refs.~\citenum{Cowan:2019pkx} and \citenum{Siegel:2022upa} for
comprehensive reviews.  Here, I only review a few observational facts and
discuss the implications of the latest theoretical models and
observational constraints on \ac{NS} mergers.

There are three well established facts about the $r$-process production.
First, $r$-process material is preferentially produced by rare, prolific
events. This is needed to explain the large scatter of Eu abundances at
low Fe~\cite{Hotokezaka:2018aui, 2022ApJ...936...84R} and the enrichment
of the ultra-faint dwarf galaxy Reticulum~II by a single
event~\cite{Ji:2015wzg}, as well as the large differences in abundances
inferred for the early Solar system and the current local \ac{ISM} from
meteorites and deep-sea sediments,
respectively~\cite{2015NatCo...6.5956W, 2021Sci...372..742W,
Hotokezaka:2015zea, Cote:2021zkj}. Second, $r$-process elements are not
co-produced with $\alpha$ elements, ruling out regular core-collapse
supernovae as the main source. This is evidenced by studies of metal-poor
stellar populations in different sites~\cite{Holmbeck:2019xnd,
2023ApJ...959...60P, Frebel:2023hsk, 2021AJ....162..229R}. Third, a
significant part of the $r$-process enrichment must closely follow star
formation, to explain the knee in $[\mathrm{Eu}/\mathrm{Fe}]$ for
$[\mathrm{Fe}/\mathrm{H}] \gtrsim -1$~\cite{Cote:2018qku,
Kobayashi:2022qlk}.

As further discussed in Sec.~\ref{sec:embright}, \ac{NS} mergers can
eject neutron-rich material through a variety of mechanisms.
State-of-the-art simulations, including sophisticated neutrino transport
and \ac{GRMHD}, show that these outflows robustly produce $r$-process
elements~\cite{Fernandez:2018kax, Miller:2019dpt, Fujibayashi:2022ftg,
  Kiuchi:2022nin, Combi:2023yav, Sprouse:2023cdm},
including both ``light'' $r$-process elements ($A \simeq 82$) and
``heavy'' $r$-process elements at the second and third peaks, $A \simeq
130$ and $A \simeq 195$, respectively. The abundance patterns vary
depending on the binary properties, but they are typically within a
factor of a few of the Solar $r$-process
residuals~\cite{Fujibayashi:2022ftg}. The total ejected mass predicted by
theory models is a few${}\times 10^{-2}\,M_\odot$ per event, in good
agreement with the estimates from AT2017gfo~\cite{Kawaguchi:2018ptg}.

Overall, that $r$-process elements are produced in \ac{NS} mergers is
well established both observationally and theoretically. However,
systematic uncertainties remain on both fronts. While there has been
significant progress in the last few years in the modeling of thermal and
non-thermal radiation from kilonovae~\cite{Brethauer:2025plw,
Domoto:2026fnx}, including non-\ac{LTE} effects~\cite{Pognan:2022pix,
Pognan:2023qhw, Tarumi:2023apl, Chiba:2026flt, 2026LRCA...12....7B},
ejecta-mass estimates remain model dependent~\cite{Dietrich:2020efo}, and
the identification of specific elements in observed
kilonovae~\cite{Watson:2019xjv, Hotokezaka:2023aiq, Gillanders:2023zys,
JWST:2023jqa} remains challenging. On the theory side, uncertainties
arise primarily from two sources. First, there are only a handful of
``full-physics'' simulations that extend sufficiently in time to measure
the full nucleosynthesis yields from binaries~\cite{Fujibayashi:2022ftg,
Kiuchi:2022nin, Sprouse:2023cdm}. Second, these simulations still have
large systematics~\cite{Foucart:2022bth}, for example because they do not
model neutrino flavor conversion~\cite{Qiu:2025kgy}, or cannot resolve
the \ac{GRMHD} turbulence during and after the
merger~\cite{Radice:2024gic}.

\begin{figure}[t]
\begin{center}
\includegraphics[width=0.75\textwidth]{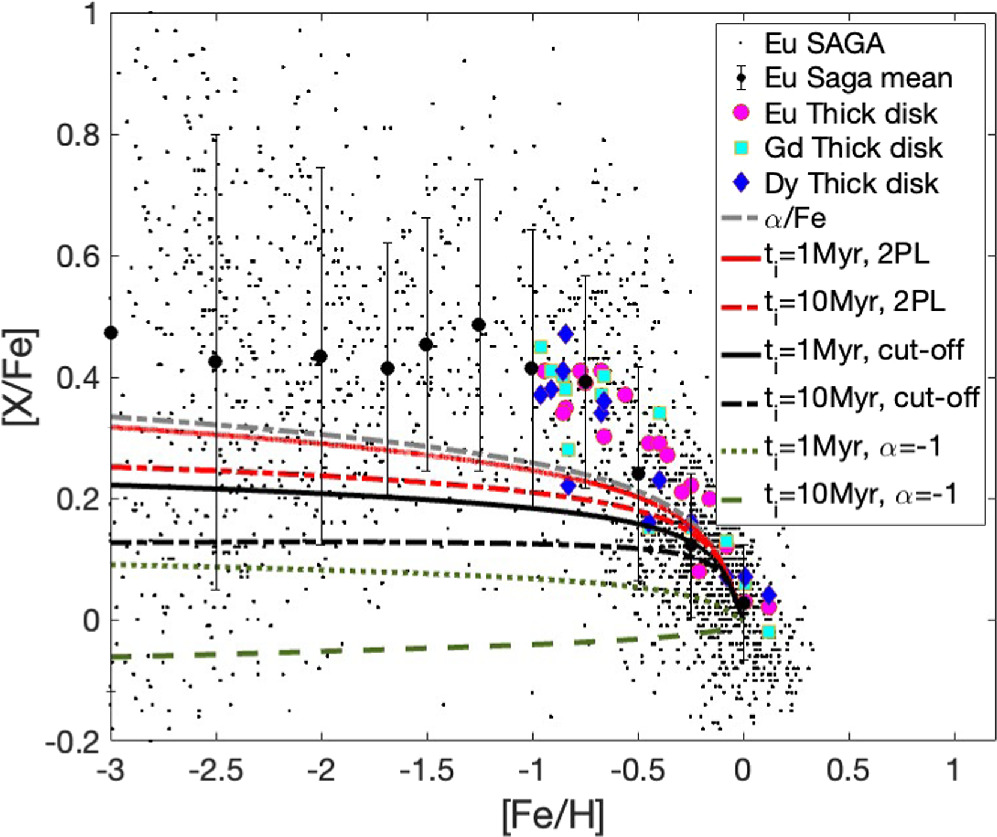}
\end{center}
\caption{Abundances of $r$-process elements relative to iron as a function
of metallicity. Small dots show Eu abundances from the SAGA
database~\cite{Suda:2008na}; large symbols show Eu, Gd, and Dy in
thick-disk stars~\cite{Mishenina:2013vxa, Mishenina:2022qcm}. Curves show
one-zone chemical-evolution models with merger delay-time distributions
inferred from Galactic binary \acp{NS} (red and black) and with a
$t^{-1}$ delay-time distribution (green), for minimum delays $t_i = 1$
and $10\,\mathrm{Myr}$. The gray dashed curve is the corresponding model
for $\alpha$ elements. Delay-time distributions based on observed Galactic
binaries reproduce the plateau and the knee at $[\mathrm{Fe}/\mathrm{H}]
\simeq -1$, while the $t^{-1}$ models do not. Reproduced from
Ref.~\citenum{Maoz:2024gch}: D.~Maoz and E.~Nakar, ``The Neutron Star
Merger Delay-time Distribution, R-process `Knees,' and the Metal Budget
of the Galaxy,'' Astrophys.\ J.\ \textbf{982}, 179 (2025),
\protect\url{http://dx.doi.org/10.3847/1538-4357/ada3bd}, under a CC BY
4.0 license.}
\label{fig:rprocess-eufe}
\end{figure}

Given that \ac{NS} mergers are the only confirmed source of $r$-process
elements, a minimal model for the Galactic chemical evolution of these
elements should start with only \ac{NS} mergers as their
source~\cite{Cote:2018qku, Kobayashi:2022qlk}. The key question is
whether such a model is viable, or if additional sources need to be
considered.  To be clear, the issue is not whether other astrophysical
events can produce $r$-process material: it is likely that, e.g.,
neutrino-driven winds from core-collapse
supernovae~\cite{Arcones:2012wj, Arcones:2022jer} and magnetar
flares~\cite{Patel:2025frn,Pitik:2026twv} produce small amounts of
$r$-process elements. However, these sources are currently thought to
provide, at most, a small contribution to the total Galactic inventory
of these elements.  Three serious challenges have been mounted against
the minimal model just described. First, \ac{NS} binaries receive a
natal kick\footnote{However, large natal kicks are not always
present~\cite{Ferdman:2013xia}.} and
might not be retained within dwarf
galaxies~\cite{Zevin:2019obe}, challenging them as the source of the
$r$-process-enriched stars observed in two Milky Way dwarf
galaxies~\cite{Ji:2015wzg, DES:2017dpb}.  Second, models with a $t^{-1}$
delay-time distribution for mergers struggle to explain the knee in
$[\mathrm{Eu}/\mathrm{Fe}]$~\cite{Cote:2018qku, Kobayashi:2022qlk}.
Third, the GWTC-6.0 binary \ac{NS} merger rate is
3.9--108\,Gpc$^{-3}$\,yr$^{-1}$ and the \ac{BH}--\ac{NS} merger rate is
5.0--32\,Gpc$^{-3}$\,yr$^{-1}$ (90\%)~\cite{LIGOScientific:2026bhc},
while the rate of $r$-process enrichment events required by chemical
evolution is 90--400\,Gpc$^{-3}$\,yr$^{-1}$~\cite{Fishbach:2026vxv, Saleem:2025bme}. The
\ac{GW} rate also appears to be in tension with that of short
\acp{GRB}~\cite{Fishbach:2026vxv, DeSantis:2026wfw}, although this has
been disputed~\cite{Kunnumkai:2026jxw, Burns:2026xas}. That said, all
these issues can be solved if a significant fraction (more than
${\sim}90\%$) of \ac{NS} mergers occur within $\lesssim
100\,\mathrm{Myr}$ of star formation~\cite{Beniamini:2016hoq,
Maoz:2024gch}. Notably, this is consistent with the delay-time
distribution inferred from observed Galactic binary \acp{NS}, which,
unlike a $t^{-1}$ distribution, reproduces the knee in
$[\mathrm{Eu}/\mathrm{Fe}]$~\cite{Maoz:2024gch}
(Fig.~\ref{fig:rprocess-eufe}).  Moreover, recent
work~\cite{Khadkikar:2026saz} calls into question often-quoted estimates
of minimum merger delay times inferred from short-\ac{GRB} host
galaxies~\cite{Nugent:2022paq, OConnor:2022lpb}, which are not supported
by non-parametric delay-time distribution models, and recent
observations point to a population of short \acp{GRB} at high
redshift~\cite{Troja:2026hmo, Mao:2026bja}.

Another challenge to the minimal model arises from the theory side.
\ac{NS} merger simulations suggest that the bulk of the $r$-process material
is produced by winds from neutrino-dominated accretion
disks~\cite{Siegel:2019mlp}. However, similar disks should also form in
collapsars~\cite{Siegel:2018zxq, Miller:2019mfl, Issa:2024sts}, i.e.,
\ac{BH}-forming core-collapse supernovae that power relativistic jets
through accretion~\cite{Woosley:1993wj, MacFadyen:1998vz,
MacFadyen:1999mk}, and in rapidly rotating white dwarfs collapsing to
form \acp{NS}~\cite{Cheong:2024hrd, Pitik:2026bjm}. Moreover, in
magnetorotational supernovae neutron-rich material can be launched
directly from the proto-\ac{NS} by magnetically driven
jets~\cite{Halevi:2018vgp, Reichert:2022bga}. As such, these events might
also be prolific sources of $r$-process elements, although, in all of
these scenarios, extreme conditions~\cite{Issa:2024sts,
Thummler:2026brh}, potentially in tension with observational
constraints~\cite{Anand:2023ujd, Rastinejad:2023ipp, Gottlieb:2026xta},
seem to be required to produce $r$-process material. That said, the
theory and modeling for these types of sources is not as mature as it is
for \ac{NS} mergers. More work is needed to clarify their potential and
identify possible multi-messenger signatures that would establish their
role in the Galactic chemical evolution of $r$-process elements.

Overall, it appears to be still possible to account for all the inventory
of $r$-process elements in the Galaxy using only \ac{NS} mergers as their
production site. This model could be confirmed or refuted as theory
models improve, and with future observations. In particular,
next-generation \ac{GW} experiments, such as the Einstein
Telescope~\cite{ET:2025xjr} and Cosmic Explorer~\cite{Evans:2021gyd},
will be able to measure the redshift distribution of \ac{NS} mergers and
will constrain or measure the early merger channel for \ac{NS} binaries.

\section{Long GRBs from mergers?}\label{sec:longgrb}

In the standard paradigm, long \acp{GRB} are powered by
collapsars~\cite{Woosley:2006fn} (Sec.~\ref{sec:rprocess}) and short
\acp{GRB} by \ac{NS} mergers~\cite{Nakar:2007yr, Berger:2013jza}. As
anticipated in Sec.~\ref{sec:intro}, recent observations challenge this
picture~\cite{Zhang:2024syc}. Only a handful of long \acp{GRB} have
been followed by a candidate kilonova~\cite{Rastinejad:2024zuk}. The two
strongest candidates are GRB 211211A~\cite{Rastinejad:2022zbg,
Troja:2022yya, Yang:2022qmy, Gompertz:2022jsg, Mei:2022ncd} and GRB
230307A~\cite{JWST:2023jqa, Yang:2023mqt, Sun:2023rbr,
Gillanders:2023zys}. Others, less clear-cut, have been identified in
archival data, such as GRB 060614~\cite{Yang:2015pha, Jin:2015txa}. In
both of the strongest cases, the prompt emission lasted tens of
seconds, deep limits rule out an accompanying supernova, and the optical
and near-infrared emission shows a red excess consistent with a kilonova,
although it has also been interpreted as thermal emission from heated
dust~\cite{Waxman:2022pfm, Arunachalam:2025rnd}. JWST spectra of GRB
230307A show an emission feature attributed to
tellurium~\cite{JWST:2023jqa}, although this interpretation rests on a
single line in a single spectrum. A uniform
analysis of \ac{GRB} kilonovae finds that those following long \acp{GRB}
have larger masses of red ejecta than those following short
\acp{GRB}~\cite{Rastinejad:2024zuk}, which is suggestive of asymmetric
binaries producing massive disks (Sec.~\ref{sec:embright}), although all
the caveats on the interpretation of kilonovae discussed in
Sec.~\ref{sec:rprocess} apply.

On the theory side, it is difficult to reconcile many-seconds-long
\acp{GRB} with \ac{NS} mergers. Once neutrino cooling becomes
inefficient, after ${\sim}1\,\mathrm{s}$~\cite{Beloborodov:2008nx,
Zhang:2024syc}, nuclear recombination drives powerful winds that unbind
most of the disk~\cite{Metzger:2008av, Metzger:2008jt, Lee:2009uc,
Fernandez:2013tya}. Indeed, seconds-long neutrino-radiation \ac{GRMHD}
simulations of \ac{BH}--\ac{NS} mergers find that the strong
Poynting-flux phase lasts only
${\sim}0.5$--$2\,\mathrm{s}$~\cite{Hayashi:2021oxy, Hayashi:2022cdq}.
That said, Refs.~\citenum{Gottlieb:2023est, Gottlieb:2023sja} find that
massive disks ($\gtrsim 0.1\,M_\odot$), as expected in asymmetric
binaries, can power jets of roughly constant luminosity for
${\sim}10\,\mathrm{s}$ before becoming magnetically arrested. However,
these simulations did not include neutrino cooling or nuclear
recombination, the physical processes expected to terminate the
accretion. Possible implications of the scenario of
Refs.~\citenum{Gottlieb:2023est, Gottlieb:2023sja} are discussed in
Ref.~\citenum{Perna:2024qnk}.

Overall, whether these events are powered by \ac{NS} mergers or by rare
stellar explosions is still debated~\cite{Barnes:2023ixp,
Arunachalam:2025rnd}. A collapsar origin for GRB 211211A is possible,
albeit only for a narrow range of parameters~\cite{Barnes:2023ixp}, and
collapsar models producing only light $r$-process elements can reproduce
the light curves of both events~\cite{Ristic:2025nzm}, which challenges
the interpretation of their red emission as evidence for lanthanides.
White dwarf--\ac{NS} mergers~\cite{Yang:2022qmy, Chrimes:2025mfy} and the
\ac{AIC} of magnetized, rapidly rotating white
dwarfs~\cite{Cheong:2024hrd, Pitik:2026bjm} can also power seconds-long
jets, and the latter also produces neutron-rich outflows.  \Ac{AIC},
however, requires strong initial magnetic fields and rapid rotation, and
it is not known whether such progenitors are realized in nature.
Long-lived magnetar engines have also been invoked, e.g., for the
extended soft X-ray emission of the short \ac{GRB} EP250704a/GRB
250704B~\cite{Li:2026nuw}.  Late-time radio observations of short
\acp{GRB} and of GRB 211211A have found no evidence for the emission
expected from the interaction of the ejecta, energized by the magnetar
spin-down, with the circumburst medium, and have been used to constrain
this scenario~\cite{Metzger:2013cka, Schroeder:2020qbf, Ricci:2020oyt,
Schroeder:2025vcl}. It is not clear, however, how constraining these
limits are: the efficiency with which these shocks produce radio emission
is uncertain~\cite{Park:2014lqa, Santana:2013saa, Margalit:2021kuf}, and
the \ac{AIC} models discussed above do not require the magnetar to have a
large amount of rotational energy, so they easily evade these
constraints.

With only a handful of candidates, the question remains open. Both of
the strongest candidates were within the distance range expected for
binary \ac{NS} mergers in the next \ac{GW} observing run, and the detection of an
inspiral \ac{GW} signal in coincidence with a long \ac{GRB} would
establish (or refute) its merger origin.

\section{Tidal effects and the EOS}\label{sec:tides}
The structure of \acp{NS} is encoded in the \ac{GW} signal they produce
when inspiraling and merging with other compact objects. The leading-order
finite-size corrections to the post-Newtonian theory for inspiraling
point particles arise due to spin induced quadrupole~\cite{Poisson:1997ha,
Laarakkers:1997hb} and tidal response of the stars~\cite{Flanagan:2007ix,
Damour:2012yf, Dietrich:2020eud}.
The latter effect has been measured for GW170817~\cite{De:2018uhw,
LIGOScientific:2018cki}, and has been included in analyses of the
\ac{BH}--\ac{NS} events~\cite{Gonzalez:2022prs}. The dephasing induced by tidal effects can be
quantified in terms of the static tidal response of \acp{NS} to an
external tidal field, encoded by the Love numbers. In particular, the
leading order correction to the accumulated post-Newtonian phase
$\Psi(f)$ is proportional to~\cite{Favata:2013rwa}
\begin{equation}
  \tilde\Lambda = \frac{16}{13} \frac{(M_A + 12 M_B) M_A^4}{M^5} \Lambda_A + (A \leftrightarrow B),
\end{equation}
where $M_A, M_B$ are the gravitational masses of the two stars at infinite separation, $M = M_A + M_B$, and
\begin{equation}\label{eq:lambda}
  \Lambda_A = \frac{2}{3} k_{2,A} \left( \frac{c^2 R_A}{G M_A} \right)^{5},
\end{equation}
$k_{2,A}$ being the quadrupolar, gravito-electric, Love number of compact
object $A$. Note that for \acp{BH} the static Love numbers vanish, $k_\ell = 0$, for
all multipoles~\cite{Binnington:2009bb, Damour:2009vw, Chia:2020yla}. As seen from
Eq.~\eqref{eq:lambda}, $\Lambda$ depends very strongly on the compactness
of the \ac{NS}. As such even relatively coarse measurements of $\Lambda$
result in stringent constraints on the \ac{NS} radius. The implications
for the \ac{EOS} of \acp{NS} are reviewed in, e.g.,
Ref.~\citenum{Chatziioannou:2024jsr}.

\begin{figure}[t]
\begin{center}
\includegraphics[width=0.75\textwidth]{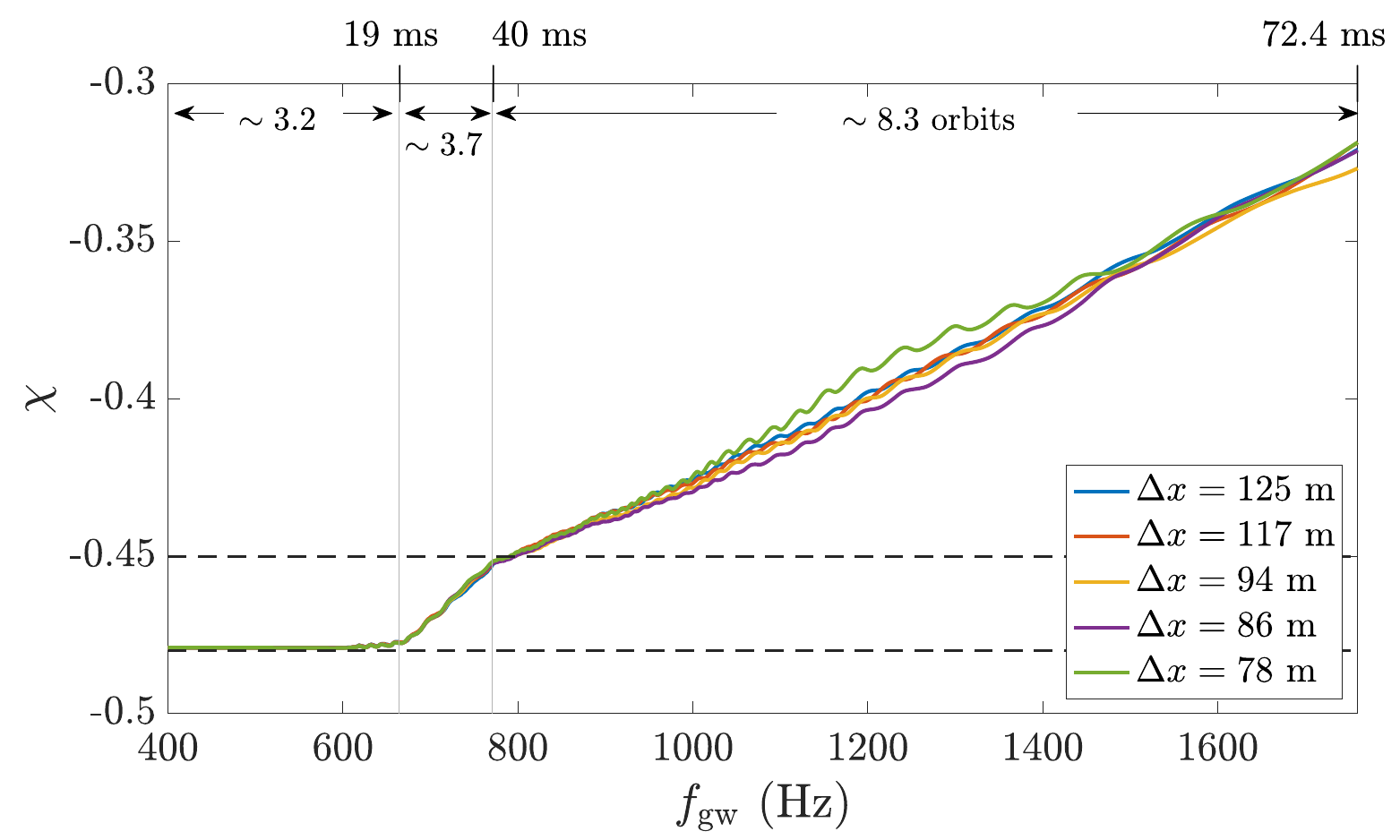}
\end{center}
\caption{Dimensionless spin $\chi$ of one of the \acp{NS} as a function
of the \ac{GW} frequency $f_{\rm gw}$ in a numerical-relativity simulation
of an equal-mass binary with both stars spinning retrogradely with $\chi =
-0.48$ (SLy4 \ac{EOS}). Colors correspond to different grid resolutions
$\Delta x$. The spin is constant until the $f$-mode resonance sets in at
$f_{\rm gw} \simeq 670$\,Hz. The dashed lines mark the spin at the start
and end of the linear resonance window. Beyond it, the resonance persists
in the nonlinear regime until merger, and the spin magnitude decreases by
${\sim}33\%$ overall. The top axis gives the time and the number of orbits
before, during, and after the linear window. Reproduced from
Ref.~\citenum{Kuan:2024jnw}: H.-J.~Kuan, K.~Kiuchi, and M.~Shibata,
``Tidal resonance in binary neutron star inspirals: A high-precision study
in numerical relativity,'' Phys.\ Rev.\ Lett.\ \textbf{135}, 141403
(2025), \protect\url{http://dx.doi.org/10.1103/j3zk-z17h}, under a CC BY 4.0 license.}
\label{fig:tides-spinup}
\end{figure}

A difficulty with the measurement of tidal effects is that, as a
consequence of the effacement principle~\cite{Damour:1983a}, they enter at
5th post-Newtonian order. This has two consequences. First, most of the
information about tides is encoded in the high-frequency part of the
signal, where current \ac{GW} detectors are not so sensitive~\cite{Damour:2012yf,
Radice:2020ddv}. Second, and most importantly, tides are the highest order effect
included in waveform models. Because the leading-order post-Newtonian
term alone is not accurate in the late inspiral~\cite{Bernuzzi:2012ci},
tidal corrections are included in resummed form~\cite{Bernuzzi:2014owa},
together with perturbative terms of formally higher order than those
known for the point-particle sector~\cite{Henry:2020ski, Bini:2020flp,
Cheung:2020sdj, Kalin:2020lmz, Jakobsen:2023pvx, Schulze:2026ewu}. As a
consequence, the
measurement of $\tilde\Lambda$ can be biased by the presence of other,
unmodelled high-frequency effects~\cite{Favata:2013rwa, Wade:2014vqa}.

Effects beyond the static tide limit are often collected together under
the name of \emph{dynamical} or \emph{post-adiabatic}
tides~\cite{Hinderer:2016eia, Abac:2023ujg}.
These are finite-frequency corrections to the tidal response of the
\ac{NS}, including due to the excitation of specific oscillation modes
within the stars. If these effects are present, then \ac{GW} measurements
do not actually constrain $\tilde\Lambda$ as computed from the static
theory, but a ``dressed'' version with a dynamical form
factor~\cite{Steinhoff:2016rfi, Steinhoff:2021dsn, Pitre:2023xsr,
Miao:2026rie}. Effective descriptions of this kind, however, do not
capture all post-adiabatic terms, such as those that appear in
post-Minkowskian calculations of the scattering of tidally interacting
bodies~\cite{Bini:2020flp, Cheung:2020sdj, Kalin:2020lmz,
Jakobsen:2023pvx, Schulze:2026ewu}. Nonlinear tidal responses have also
been computed~\cite{Pani:2025qxs}. The fundamental oscillation mode of \acp{NS} ($f$-mode)
has a characteristic frequency above the contact frequency for \ac{NS}
binaries. As such, the main correction to the static theory in the late
inspiral arises due to its non-resonant excitation~\cite{Pratten:2019sed,
Pratten:2021pro}. However, in the case of spinning \acp{NS}, the mode
splits into a prograde and a retrograde mode.  The latter is resonant
when $\omega_{\rm GW} \simeq \omega_f - 2\,\Omega_{\rm NS}$, $\omega_f$
being the frequency of the $f$-mode of the nonrotating star and
$\Omega_{\rm NS}$ the angular velocity of the star, up to rotational
corrections to the mode frequency~\cite{Ho:1998hq, Kuan:2024jnw}. This
requires retrograde spin frequencies of several hundred
Hz~\cite{Ho:1998hq}.  For nonrotating \acp{NS},
current numerical relativity simulations cannot distinguish the effect of
the non-resonant excitation of the $f$-mode from other corrections to the
point-particle sector of the waveform models~\cite{Gamba:2022mgx}. The impact of
dissipative processes, such as viscosity, on the inspiral has also been
studied~\cite{Bildsten:1992my, Kochanek:1992wk, Lai:1993di,
Arras:2018fxj, Ripley:2023lsq, HegadeKR:2024slr}. However, dissipative
effects are expected to be very small for nucleonic
stars~\cite{HegadeKR:2026iou}, although they could be larger if more
exotic degrees of freedom, such as hyperons, are
present~\cite{Ghosh:2023vrx}.

Another class of dynamical tidal effects arise due to the excitation of
$g$-modes, associated with buoyancy and
stratification~\cite{1994ApJ...426..688R, Lai:1993di}. These modes would
likely be excited in the early inspiral (${\sim}50\ {\rm Hz}$), unless
\acp{NS} have a strong density discontinuity, for example due to a phase
transition to deconfined matter~\cite{Zhao:2022toc, Pereira:2025xsi,
Counsell:2025hcv}. If detected, $g$-modes would provide interesting
constraints on the stratification profile within \acp{NS}. While linear
perturbation theory calculations find that the effect of resonant
excitation of $g$-modes should be modest~\cite{Lai:1993di, Ho:1998hq,
Yu:2016ltf, Gao:2026sbm}, second order calculations suggest that the mode
could be resonantly locked~\cite{Kwon:2024zyg, Kwon:2025zbc}, which would
significantly strengthen the signal.  Such non-linear effects have been
studied by a number of authors~\cite{Weinberg:2013pbi,
Venumadhav:2013nla, LIGOScientific:2018ehx, Yu:2022fzw, Pitre:2025qdf}.
Numerical relativity simulations of binaries with rapidly and
retrogradely spinning \acp{NS} by Kuan et al.~\cite{Kuan:2024jnw} found
that nonlinear self-interaction extends the resonance window of the
retrograde $f$-mode, so that the resonance persists until the final
plunge (Fig.~\ref{fig:tides-spinup}). Numerical relativity simulations
have only recently resolved the resonant tidal excitation of a $g$-mode,
finding an amplitude consistent with linear theory~\cite{Most:2026gmode}.
The anharmonic locking predicted
for $g$-modes has not yet been demonstrated in full nonlinear theory.

\section{Which binaries are EM bright?}\label{sec:embright}
One of the key goals of \ac{NS} merger theory is to connect the masses
and spins of a binary, which are constrained by \ac{GW} observations, to
the properties of its ejecta and jets, which power the \ac{EM}
counterparts. This mapping depends parametrically on the fundamental
physics of \acp{NS}, such as the \ac{EOS} of dense matter and the physics
of neutrinos, so connecting binary properties to \ac{EM}
counterparts can constrain this physics, provided that the theory is
sufficiently accurate. At zeroth order, the question is which binaries
have a detectable counterpart and which are invisible to \ac{EM}
observatories~\cite{Chatterjee:2019avs}. More refined approaches extract
more than one bit of information from the \ac{EM} emission,
obtaining sharper, but also more model-dependent, constraints.

\subsection{Merger outcomes and ejecta}\label{sec:embright-outcomes}
In the case of binary \ac{NS} mergers, the presence of an \ac{EM}
counterpart, as well as its properties, depend on the outcome of the
merger~\cite{Shibata:2017xdx, Radice:2020ddv}. The latter, in turn,
depends on the properties of the binary, as well as on the \ac{EOS} of the
hot, ultra-dense matter formed in these mergers. Numerical relativity
simulations have found that, to leading order, the outcome can be
predicted given just the total mass of the binary $M = M_1 + M_2$ and the
maximum mass of a cold, nonrotating \ac{NS}, $M_{\rm
TOV}$~\cite{Hotokezaka:2011dh, Baiotti:2016qnr, Chatziioannou:2024jsr}.
Thermal and rotational support are
absorbed in the values of $M/M_{\rm TOV}$ separating the different
outcomes.  Binaries with $M$ above a threshold of ${\simeq}1.25$--$1.5\,
M_{\rm TOV}$ collapse to a \ac{BH} within about a millisecond of contact
(prompt collapse). Below this threshold and down to $M \simeq 1.2\,
M_{\rm TOV}$, the remnant is a hypermassive
\ac{NS}, supported by differential rotation, which places a large
fraction of its mass in a centrifugally supported outer
torus~\cite{Kastaun:2016yaf, Hanauske:2016gia}. Such a remnant can
collapse within tens of milliseconds, while \ac{GW} emission is still
draining its angular momentum, or survive for several hundred
milliseconds, until magnetically driven turbulence erases its
differential rotation~\cite{Bernuzzi:2015opx, Zappa:2017xba,
Radice:2020ddv, Perna:2024qnk}. Lighter binaries form supramassive
remnants, which are supported by uniform rotation and collapse only after
spinning down on poorly known timescales of seconds to
hours~\cite{Radice:2018xqa, Margalit:2022rde}, or, if $M \lesssim M_{\rm
TOV}$, stable \acp{NS}. Because $M_{\rm TOV}$ is only bracketed between
${\sim}2\, M_\odot$, from pulsar timing~\cite{Demorest:2010bx,
Antoniadis:2013pzd, Fonseca:2021wxt}, and ${\sim}2.9\, M_\odot$, from
causality and the tidal deformability of GW170817~\cite{Rhoades:1974fn,
Godzieba:2020tjn}, the binary masses
alone cannot exclude any of these outcomes for the observed events.

\begin{figure}[t]
\begin{center}
\includegraphics[width=0.75\textwidth]{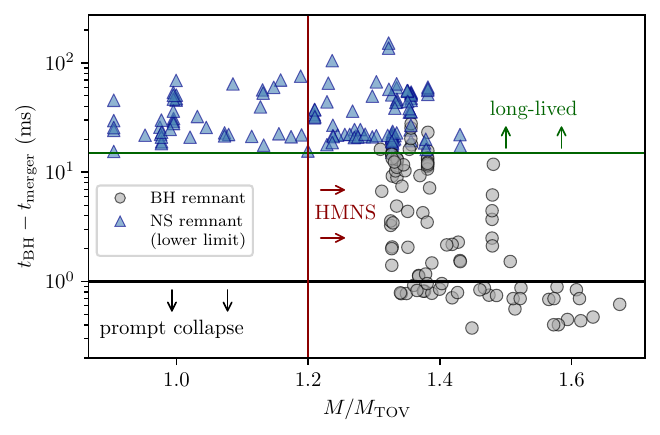}
\end{center}
\caption{Time of \ac{BH} formation after merger as a function of
$M/M_{\rm TOV}$ for 226 numerical-relativity simulations from the CoRe
database~\cite{Dietrich:2018phi, Gonzalez:2022mgo}. Gray circles mark
simulations that collapsed to a \ac{BH}. Blue triangles mark simulations
in which the remnant survived to the end of the run, so their collapse
times are lower limits. A similar figure appears in
Ref.~\citenum{Perna:2024qnk}.}
\label{fig:embright-tbh}
\end{figure}

These thresholds shift at the ten-percent level with the mass ratio, the
spins, and properties of the \ac{EOS} beyond $M_{\rm TOV}$, such as its
thermal and compositional dependence~\cite{Radice:2020ddv,
Papenfort:2022ywx, Karakas:2024avr, Neuweiler:2025klw}. Near $M/M_{\rm
TOV} \sim 1.35$, the collapse time scatters by orders of magnitude
depending on the \ac{EOS} and the mass ratio
(Fig.~\ref{fig:embright-tbh})~\cite{Radice:2018xqa, Margalit:2022rde}.
Since the long-term evolution of the remnant cannot yet be simulated
systematically, the only well-understood boundary is prompt collapse,
which can be identified with short simulations~\cite{Hotokezaka:2011dh,
Bauswein:2013jpa, Bauswein:2017vtn, Koppel:2019pys, Bauswein:2020xlt,
Kashyap:2021wzs, Perego:2021mkd, Kolsch:2021lub, Papenfort:2022ywx}. For
equal-mass binaries, prompt collapse sets in above a threshold mass
$M_{\rm thr} = k_{\rm th} M_{\rm TOV}$, where $k_{\rm th} \simeq
1.25$--$1.5$ for \acp{EOS} with $M_{\rm TOV} \gtrsim 2\, M_\odot$. The
coefficient $k_{\rm th}$ correlates with the compactness of the
maximum-mass configuration, $\mathcal{C}_{\max} = G M_{\rm TOV}/(c^2
R_{\max})$~\cite{Bauswein:2013jpa, Bauswein:2017vtn, Kashyap:2021wzs}.
A fit to a different set of 227 numerical-relativity simulations
gives~\cite{Kashyap:2021wzs}
\begin{equation}\label{eq:embright-kth}
    k_{\rm th} \simeq -3.36\, \mathcal{C}_{\max} + 2.35\,.
\end{equation}

The outcome sets both the amount and the composition of the ejecta. For
comparable-mass binaries, $q = M_2/M_1 \gtrsim 0.75$, dynamical mass
ejection is driven by the bounce of the remnant after contact, so a
prompt collapse unbinds very little matter~\cite{Hotokezaka:2012ze,
Bauswein:2013yna, Radice:2018pdn}. More asymmetric binaries tidally
disrupt the secondary and can form massive disks even when the \ac{BH}
forms promptly~\cite{Dietrich:2016hky, Bernuzzi:2020txg}. Without prompt
collapse, or for $q \lesssim 0.75$, the dynamical ejecta amount to
$10^{-4}$--$10^{-2}\, M_\odot$~\cite{Hotokezaka:2012ze,
Bauswein:2013yna, Sekiguchi:2015dma, Radice:2018pdn}, so for most
binaries the dominant source of ejecta is the
disk~\cite{Fernandez:2013tya, Just:2014fka, Fujibayashi:2020dvr,
Fujibayashi:2022ftg}. The disk mass ranges from less than $0.01\,
M_\odot$ for the prompt collapse of comparable-mass binaries to a few
tenths of $M_\odot$ for long-lived remnants or unequal-mass mergers. It
correlates tightly with the compactness of the secondary \ac{NS}, which
is a proxy both for the lifetime of the remnant and for how easily the
secondary is tidally disrupted~\cite{Radice:2018pdn,
Kruger:2020gig, Dietrich:2020efo}: the fit of Lund et
al.~\cite{Lund:2024fjk} to 112 simulations, mostly of nearly equal-mass
binaries, has an rms error of ${\sim}0.04\, M_\odot$.

\begin{figure}[t]
\begin{center}
\parbox{0.495\textwidth}{\centering
  \includegraphics[width=0.495\textwidth, trim=10 10 27 8, clip]{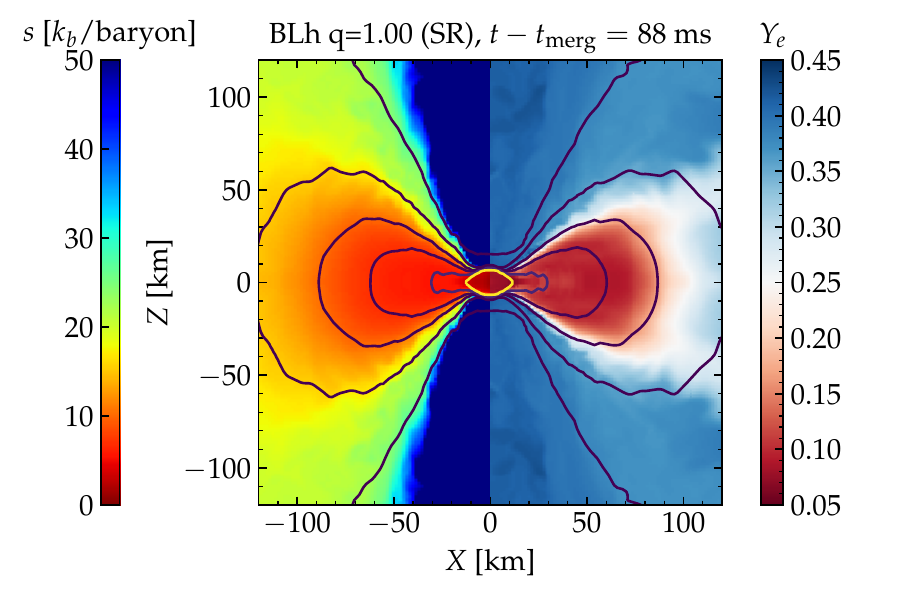}\\
  \footnotesize (a)}%
\hfill
\parbox{0.495\textwidth}{\centering
  \includegraphics[width=0.495\textwidth, trim=10 10 27 8, clip]{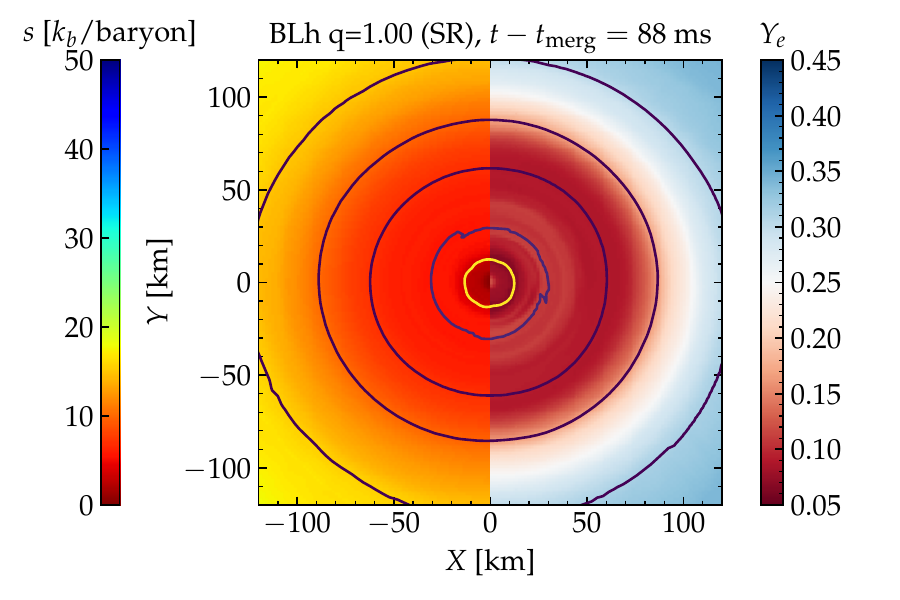}\\
  \footnotesize (b)}
\end{center}
\caption{Long-lived remnant of an equal-mass, GW170817-like binary \ac{NS}
merger simulated with the BLh \ac{EOS}, $88$\,ms after merger, in the meridional
(a) and equatorial (b) planes. The left half of each panel shows the
entropy per baryon, $s$, and the right half the electron fraction, $Y_e$.
Contours mark rest-mass densities of $10^{13}$, $10^{12}$, $10^{11}$,
$10^{10}$ and $10^{9}\,\mathrm{g\,cm^{-3}}$, from the center outward.
The polar regions, irradiated by neutrinos, reach $Y_e \gtrsim 0.3$,
while the dense disk remains neutron rich. From Ref.~\citenum{Nedora:2020hxc}: V.~Nedora et al.,
``Numerical Relativity Simulations of the Neutron Star Merger GW170817:
Long-Term Remnant Evolutions, Winds, Remnant Disks, and
Nucleosynthesis,'' Astrophys.\ J.\ \textbf{906}, 98 (2021),
\protect\url{http://dx.doi.org/10.3847/1538-4357/abc9be}.
\copyright~AAS. Reproduced with permission.}
\label{fig:embright-remnant}
\end{figure}

Several overlapping mechanisms unbind the disk~\cite{Siegel:2019mlp,
Radice:2020ddv}. Immediately after the merger, the disk accretes at
$\dot{M} \sim 0.1$--$1\, M_\odot\, {\rm s}^{-1}$, is cooled by
neutrinos, and remains thin and tightly bound, with electron degeneracy
driving its midplane to $Y_e \sim 0.1$~\cite{Chen:2006rra,
Siegel:2017jug, De:2020jdt}. The neutrinos emitted by the disk and, if
present, by a surviving massive \ac{NS} drive a wind of up to
${\sim}10^{-2}\, M_\odot$, which they also irradiate to $Y_e \sim
0.3$--$0.5$ (Fig.~\ref{fig:embright-remnant})~\cite{Dessart:2008zd,
Perego:2014fma, Fujibayashi:2017xsz, Nedora:2020hxc, Jacobi:2025eak}.
After a viscous time of hundreds of milliseconds to a second, the
accretion rate drops below the threshold for neutrino cooling and the
disk becomes advective. The release of ${\sim}7$\,MeV per baryon by the
recombination of free nucleons into nuclei, then unbinds a large
fraction of the remaining disk material in an outflow with
characteristic velocities of $0.05$--$0.1\,c$ and with a broad
distribution of $Y_e \sim 0.1$--$0.4$~\cite{Fernandez:2013tya,
Just:2014fka, Siegel:2017nub, Lippuner:2017bfm, Fernandez:2018kax,
Fujibayashi:2020dvr, Just:2023wtj}. In long-lived remnants, one- and
two-armed deformations of the massive \ac{NS} remnant torque the disk
through spiral density waves, driving a wind of a few $10^{-2}\,
M_\odot$ at $0.1$--$0.2\, c$ with $Y_e \sim 0.2$--$0.4$ within tens of
milliseconds~\cite{Nedora:2019jhl, Nedora:2020hxc, Radice:2023xxn,
Combi:2023yav, Schianchi:2023uky}.  Magnetic fields enter in two ways.
Turbulence driven by the magnetorotational instability provides the
viscosity assumed in most disk models, and strong, ordered fields can
accelerate matter before weak reactions raise its $Y_e$. In \ac{GRMHD}
simulations, magnetized disks unbind up to ${\sim}50\%$ of their mass,
compared with ${\sim}20\%$ in viscous models, and produce more
neutron-rich outflows~\cite{Siegel:2017nub, Fernandez:2018kax,
Christie:2019lim, Hayashi:2022cdq, Ristic:2026vka}. However, the
strength and topology of the field produced by the merger remain
uncertain~\cite{Kiuchi:2023obe, Aguilera-Miret:2023qih,
Gutierrez:2026ngt, Kiuchi:2026pgb}.

\begin{figure}[t]
\begin{center}
\parbox{0.48\textwidth}{\centering
  \includegraphics[width=0.46\textwidth]{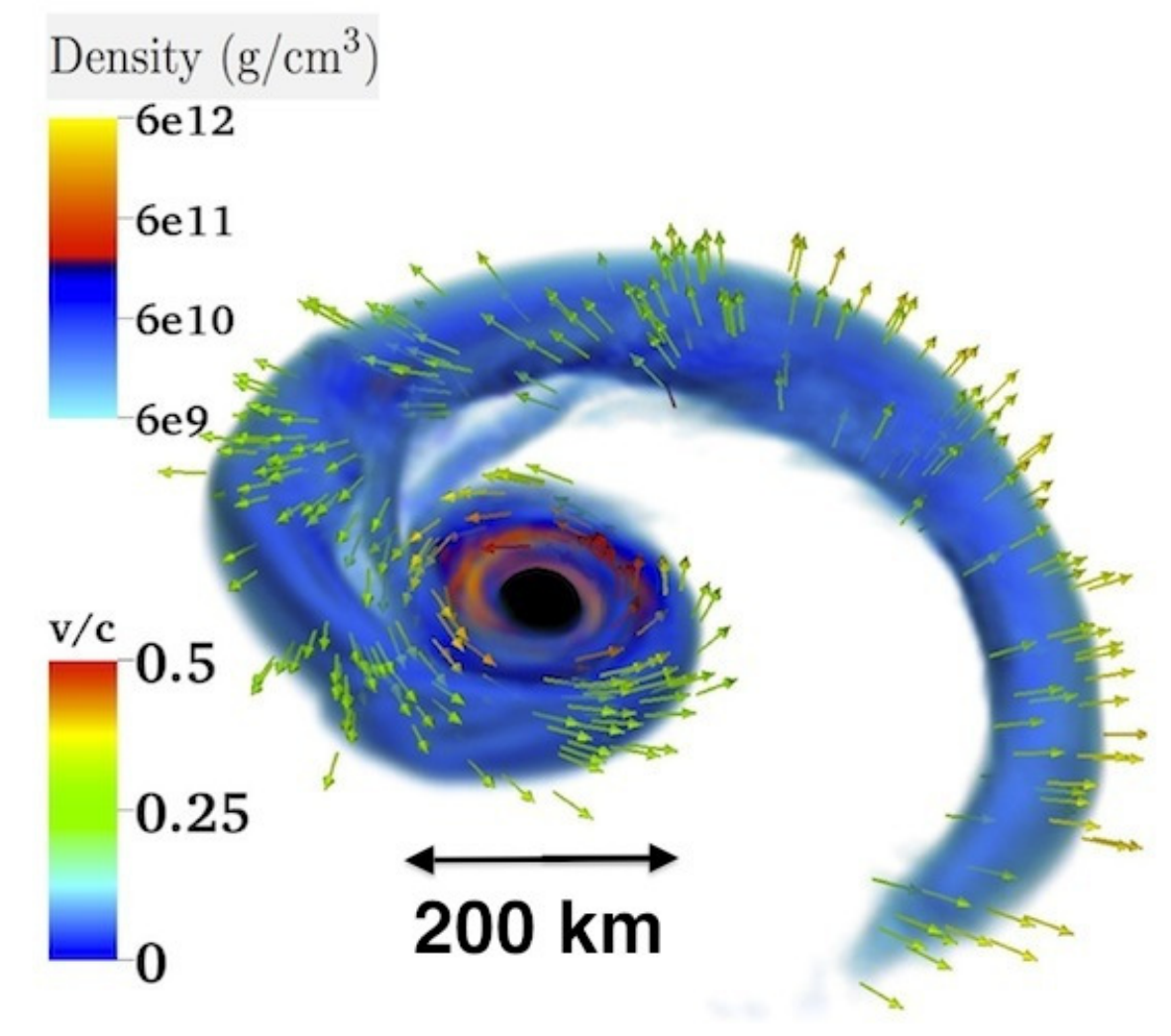}\\
  \footnotesize (a)}%
\hfill
\parbox{0.48\textwidth}{\centering
  \includegraphics[width=0.48\textwidth]{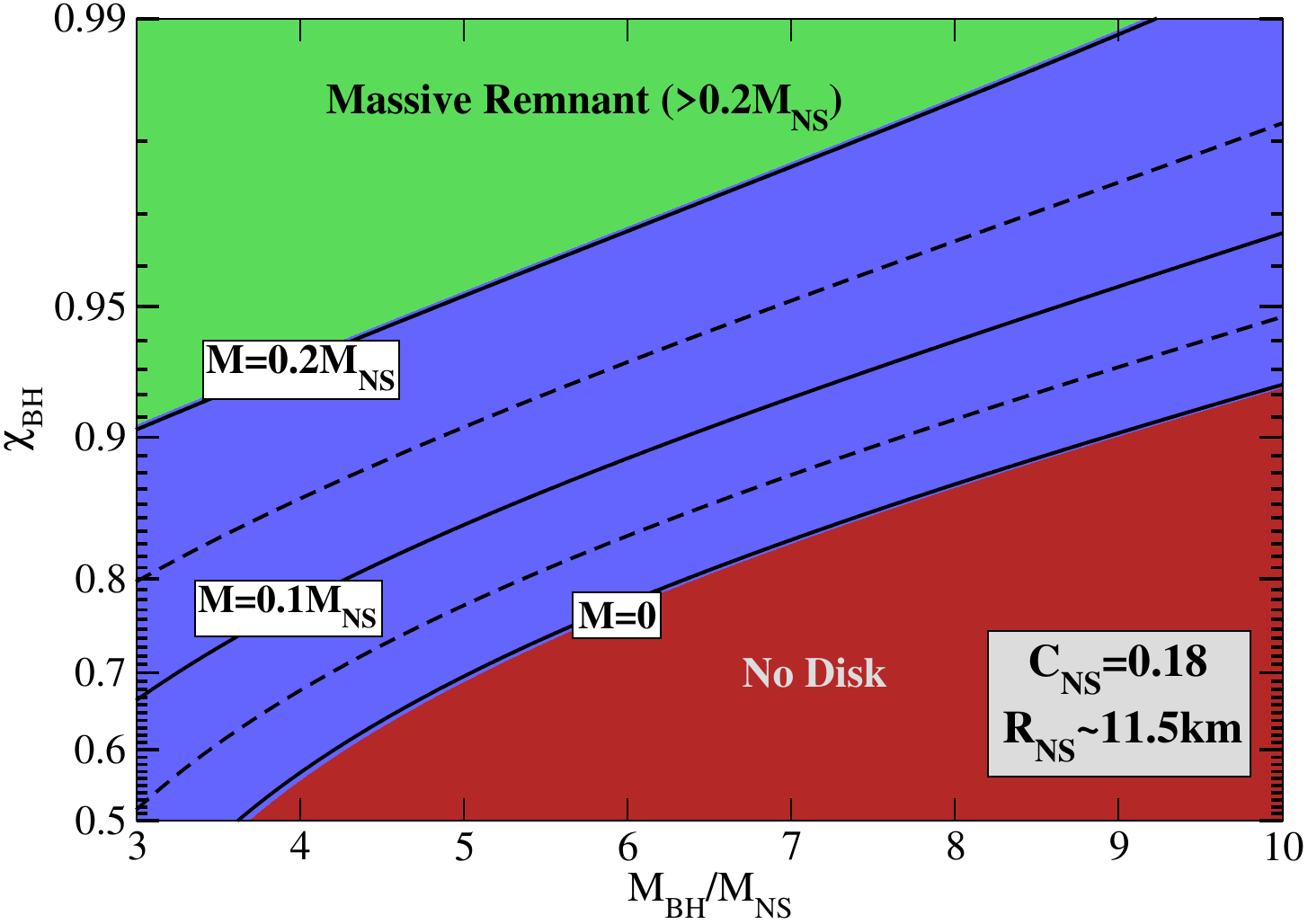}\\
  \footnotesize (b)}
\end{center}
\caption{(a) Tidal disruption of a \ac{NS} in a \ac{BH}--\ac{NS} merger.
About half of the material outside the \ac{BH} is unbound, while the
rest settles into an accretion disk. Reprinted with permission from
Ref.~\citenum{Foucart:2014nda}: F.~Foucart et al., ``Neutron
star--black hole mergers with a nuclear equation of state and neutrino
cooling: Dependence in the binary parameters,'' Phys.\ Rev.\ D
\textbf{90}, 024026 (2014),
\protect\url{http://dx.doi.org/10.1103/PhysRevD.90.024026}. Copyright 2014 by the American Physical
Society. (b) Predicted remnant disk mass as a
function of the mass ratio and of the \ac{BH} spin, for a \ac{NS} with
compactness $\mathcal{C}_{\rm NS} = 0.18$ ($R_{\rm NS} \simeq 11.5$\,km
at $M_{\rm NS} = 1.4\, M_\odot$). The contours mark disk masses of
$(0, 0.05, 0.1, 0.15, 0.2)\, M^b_{\rm NS}$, where $M^b_{\rm NS}$ is the
baryonic mass of the \ac{NS}. No bound matter is left outside the
\ac{BH} in the red region, while disks more massive than $0.2\, M^b_{\rm
NS}$ form in the green region. Reprinted with permission from
Ref.~\citenum{Foucart:2012nc}: F.~Foucart, ``Black hole--neutron star
mergers: Disk mass predictions,'' Phys.\ Rev.\ D \textbf{86}, 124007
(2012), \protect\url{http://dx.doi.org/10.1103/PhysRevD.86.124007}. Copyright 2012 by the American Physical Society.}
\label{fig:embright-bhns}
\end{figure}

For \ac{BH}--\ac{NS} binaries, the question is whether the \ac{NS} is
tidally disrupted [Fig.~\ref{fig:embright-bhns}(a)] before reaching the
\ac{ISCO} of the \ac{BH}. Comparing the tidal radius, $r_{\rm tide} \simeq
R_{\rm NS} (M_{\rm BH}/M_{\rm NS})^{1/3}$, with the \ac{ISCO} radius, $r_{\rm
ISCO} = \hat{R}_{\rm ISCO}\, G M_{\rm BH}/c^2$, gives
\begin{equation}\label{eq:embright-disrupt}
  \frac{r_{\rm tide}}{r_{\rm ISCO}} \simeq
  \frac{q^{2/3}}{\hat{R}_{\rm ISCO}\, \mathcal{C}_{\rm NS}}\,,
\end{equation}
where $q = M_{\rm NS}/M_{\rm BH}$, $\mathcal{C}_{\rm NS} = G M_{\rm
NS}/(c^2 R_{\rm NS})$, and $\hat{R}_{\rm ISCO}$ decreases from 6 for a
nonspinning \ac{BH} to 1 for a maximally spinning \ac{BH} on a prograde
orbit~\cite{Bardeen:1972fi}. This is only an order-of-magnitude
criterion: the \ac{NS} starts shedding mass before reaching $r_{\rm
tide}$, so it can be disrupted even if $r_{\rm tide}/r_{\rm ISCO}$ is
somewhat below unity. Fits to numerical-relativity simulations give the
resulting disk [Fig.~\ref{fig:embright-bhns}(b)]~\cite{Foucart:2012nc,
Foucart:2018rjc} and dynamical ejecta~\cite{Kawaguchi:2016ana,
Kruger:2020gig} masses, as well as the mass and spin of the remnant
\ac{BH}~\cite{Zappa:2019ntl, Gonzalez:2025xba}. According to these fits, a nonspinning \ac{BH}
disrupts a \ac{NS} with $\mathcal{C}_{\rm NS} = 0.15$ only if $q \gtrsim
1/4$, and one with $\mathcal{C}_{\rm NS} = 0.18$ only if $q \gtrsim 1/2$,
so for typical mass ratios, $q \lesssim 1/3$, disruption requires a
moderately to rapidly spinning \ac{BH}.
Disrupting \ac{BH}--\ac{NS} mergers can unbind up to ${\sim}0.05$--$0.1\,
M_\odot$ of cold, very neutron-rich ($Y_e \lesssim 0.1$) tidal ejecta,
concentrated in an equatorial crescent and moving at
$0.2$--$0.3\,c$~\cite{Kyutoku:2021icp}. The bound material forms a disk
of up to a few tenths of $M_\odot$, which goes through the same
neutrino-cooled and advective phases as in binary \ac{NS} mergers, and
whose winds can likewise dominate the ejecta~\cite{Fernandez:2013tya,
Just:2014fka, Foucart:2016rxm, Siegel:2017nub, Fernandez:2018kax,
Christie:2019lim}. Without a \ac{NS} remnant, however, there is likely no
spiral-wave wind, and the neutrino-driven wind is weaker, so the disk
winds are more neutron rich. \ac{BH}--\ac{NS} mergers should therefore
produce kilonovae that are redder, and more dependent on the viewing
angle, than those of binary \ac{NS} mergers, while their fast tidal
ejecta should power bright radio afterglows~\cite{Nakar:2011cw,
Hotokezaka:2015eja}.

GW230529~\cite{LIGOScientific:2024elc} is an interesting case study, as
it is the most promising \ac{BH}--\ac{NS} merger for an \ac{EM}
counterpart found so far. For a ${\sim}3.5\, M_\odot$ primary and a
$1.4\, M_\odot$ \ac{NS} with $\mathcal{C}_{\rm NS} \simeq 0.17$,
Eq.~(\ref{eq:embright-disrupt}) gives $r_{\rm tide}/r_{\rm ISCO} \simeq
0.5$ for a nonspinning \ac{BH}, and the fits of
Ref.~\citenum{Foucart:2018rjc} predict only a marginal disruption. A
prograde dimensionless spin $\chi = cJ/(GM_{\rm BH}^2) \gtrsim 0.75$,
where $J$ is the angular momentum of the \ac{BH}, would instead leave
${\sim}0.2\, M_\odot$ outside the \ac{BH}~\cite{Foucart:2018rjc,
Chandra:2024ila}, but the \ac{GW} data constrain the spin only weakly.
More generally, the fraction of \ac{BH}--\ac{NS} mergers that are
electromagnetically bright depends on the poorly known \ac{BH} spin
distribution~\cite{Zappa:2019ntl}. X-ray binaries often yield $\chi \gtrsim 0.9$, but these
measurements are model dependent~\cite{Reynolds:2020jwt}, while the
effective spins inferred from the binary-\ac{BH} population are
small~\cite{LIGOScientific:2025pvj}, although this is possibly because of the
choice of priors~\cite{Prasad:2026idz}.

\subsection{Electromagnetic counterparts}\label{sec:embright-counterparts}
Kilonovae are the most promising \ac{EM} counterparts of
\ac{GW}-detected mergers in the LIGO/Virgo/KAGRA era~\cite{Metzger:2011bv,
Nissanke:2012dj, Metzger:2019zeh}, because their emission is only mildly
anisotropic, unlike that of \ac{GRB} jets. They are powered by the
radioactive decay of freshly synthesized $r$-process
nuclei~\cite{Li:1998bw, Metzger:2010sy}, so their properties trace those
of the ejecta discussed in Sec.~\ref{sec:embright-outcomes}. Long-lived
remnants are expected to produce more ejecta, which neutrino irradiation
makes less neutron rich, suppressing the production of lanthanides.
Because lanthanide-poor matter is much less opaque, the resulting
kilonova is bluer and peaks after about a day instead of a
week~\cite{Kasen:2013xka, Tanaka:2013ana, Barnes:2013wka,
Metzger:2019zeh}. The light curves of AT2017gfo require several
$10^{-2}\, M_\odot$ of ejecta, with both lanthanide-poor and
lanthanide-rich components~\cite{Villar:2017wcc, Perego:2017wtu,
Kawaguchi:2018ptg}, which is more than the dynamical ejecta alone can
supply (Sec.~\ref{sec:embright-outcomes}).

At the time of writing, GW170817 is the only \ac{GW} event with a
confirmed \ac{EM} counterpart. The searches conducted during the
third observing run were not deep and complete enough to exclude
kilonovae like AT2017gfo for most events~\cite{Kasliwal:2020wmy}. Even
GW190425, which is commonly thought to have undergone prompt
collapse~\cite{LIGOScientific:2020aai, Foley:2020kus,
Camilletti:2022jms}, and whose follow-up covered only a fraction of its
large sky area~\cite{Coughlin:2019xfb, Hosseinzadeh:2019ifm}, could have
produced a detectable counterpart if the \ac{EOS} is very
stiff~\cite{Radice:2023zfv}, or if it was a \ac{BH}--\ac{NS}
merger~\cite{Foucart:2019bxj, Kyutoku:2020xka, Raaijmakers:2021slr}. For
the \ac{BH}--\ac{NS} mergers GW200105, GW200115~\cite{LIGOScientific:2021qlt},
and GW230518~\cite{LIGOScientific:2025slb}, the mass ratios and \ac{BH}
spins indicate that the \ac{NS} was most likely swallowed whole
(Sec.~\ref{sec:embright-outcomes}), consistent with the absence of a
counterpart in the follow-up of the first two~\cite{Anand:2020eyg}.
GW230529 might have produced a kilonova~\cite{Chandra:2024ila,
Kunnumkai:2024qmw}, but it was detected by a single interferometer and
poorly localized, so no meaningful follow-up was
possible~\cite{LIGOScientific:2024elc}.

GW170817 also launched a relativistic jet, which was viewed off
axis~\cite{Mooley:2018qfh, Ghirlanda:2018uyx}. The weak gamma-ray
burst GRB 170817A~\cite{Goldstein:2017mmi, Savchenko:2017ffs} is commonly
attributed to the breakout of the shocked cocoon inflated by the
jet~\cite{Kasliwal:2017ngb, Gottlieb:2017pju}, although emission from the
off-axis jet itself has also been proposed~\cite{Ioka:2017nzl}. It was
followed by a panchromatic afterglow produced by the interaction of the
jet with the \ac{ISM}~\cite{Troja:2017nqp, Hallinan:2017woc,
Margutti:2017cjl, Mooley:2017enz, Lazzati:2017zsj, Makhathini:2020ece}.
Which merger outcomes can launch such jets is still an open question.
Simulations show that a \ac{BH} surrounded by a magnetized disk launches
a jet, both in \ac{BH}--\ac{NS}~\cite{Paschalidis:2014qra} and in binary
\ac{NS} mergers~\cite{Ruiz:2016rai}. More recent simulations find that
the remnant \ac{NS} can also launch a jet, either before
collapsing~\cite{Kiuchi:2026thl} or as a long-lived
magnetar~\cite{Mosta:2020hlh}, but it is unclear whether such outflows
can reach the Lorentz factors of short \acp{GRB}, given the baryon
loading from the neutrino-driven wind of the remnant. Since \ac{GRB} jets
are narrowly beamed, only a small fraction of the mergers detected by
current \ac{GW} observatories will be seen on axis~\cite{Metzger:2011bv}.
Cocoon emission, however, is visible over a much wider range of viewing
angles~\cite{Lazzati:2016yxl, Lazzati:2017ocu}, and soft X-ray monitors,
such as the Einstein Probe, might detect shock cooling emission following
the breakout to ${\sim}1$\,Gpc~\cite{Dai:2026cvi}.  The situation will
change qualitatively with next-generation \ac{GW} observatories, such as
the Einstein Telescope~\cite{ET:2025xjr} and Cosmic
Explorer~\cite{Evans:2021gyd}.  Most of the mergers they detect will be
too distant for kilonova searches to succeed, and the most common
counterparts are likely to be on-axis \acp{GRB}~\cite{Ronchini:2022gwk}.

Other \ac{EM} counterparts have also been proposed. Before
merger, the interaction between the magnetospheres of the two compact
objects could power radio and X-ray precursors, if at least one of the
\acp{NS} is strongly magnetized~\cite{Hansen:2000am, Lai:2012qe,
Palenzuela:2013hu, Most:2020ami, Most:2022ayk}. The resonant tidal
excitation of oscillation modes at the crust--core interface
could also shatter the crust and produce
$\gamma$-ray flares seconds before the merger~\cite{Tsang:2011ad}. After
the merger, the interaction of the ejecta with the \ac{ISM} should produce
radio emission lasting months to years~\cite{Nakar:2011cw,
Hotokezaka:2015eja}. None of these counterparts has been unambiguously
observed yet.

\subsection{Constraints from GW170817}\label{sec:embright-gw170817}
GW170817 was a binary \ac{NS} merger with $M \simeq 2.73\, M_\odot$ and
a moderate mass ratio, $q \gtrsim 0.73$ for low-spin
priors~\cite{LIGOScientific:2017ync, LIGOScientific:2018hze}. While
ejecta-mass estimates are affected by kilonova-modeling systematics,
current models require at least ${\sim}0.03\, M_\odot$ of ejecta to
explain AT2017gfo~\cite{Perego:2017wtu, Kawaguchi:2018ptg}. This
confidently excludes prompt collapse, which would eject much less mass
at this mass ratio (Sec.~\ref{sec:embright-outcomes}), and, through the
threshold-mass relation [Eq.~(\ref{eq:embright-kth})], sets an upper
limit on $\mathcal{C}_{\max}$, i.e., a lower limit on the radius of the
maximum-mass \ac{NS}~\cite{Bauswein:2017vtn, Bauswein:2020aag,
Kashyap:2021wzs, Perego:2021mkd, Kolsch:2021lub}. More generally, the
kilonova disfavors very soft \acp{EOS}, which cannot produce enough
ejecta~\cite{Radice:2017lry, Radice:2018ozg, Coughlin:2018fis,
Dietrich:2020efo, Breschi:2021tbm, Pang:2022rzc, Breschi:2024qlc,
Koehn:2024set}.

Constraints have also been derived from the lifetime of the remnant. A
remnant surviving for $\mathcal{O}(100\,\mathrm{ms})$ naturally explains
the brightness and color evolution of AT2017gfo~\cite{Margalit:2017dij,
Shibata:2017xdx, Metzger:2018qfl}. Conversely, very long-lived or stable
remnants are disfavored, because depositing a large fraction of their
${\sim}10^{53}\,\mathrm{erg}$ of rotational energy in the ejecta would
power much brighter kilonovae~\cite{Gao:2016uwi, Sarin:2022wby,
Wang:2023qww} and radio flares~\cite{Nakar:2011cw, Schroeder:2020qbf,
Eddins:2022rlw} than observed. Combined, these arguments suggest $M_{\rm
TOV} \lesssim 2.3\, M_\odot$~\cite{Margalit:2017dij, Shibata:2017xdx,
Rezzolla:2017aly, Ruiz:2017due, Shibata:2019ctb}. However, they are model
dependent, and plausible ways to evade them have been
proposed~\cite{Radice:2018xqa, Ai:2019rre, Beniamini:2021tpy,
Margalit:2022rde, Yuan:2023fqk, Wang:2023yqy, Ai:2024zcn}. Ab initio
simulations of long-lived remnants are needed to quantify their
observational signatures~\cite{Radice:2023zlw}. Recent end-to-end
\ac{GRMHD} neutrino-radiation simulations of GW170817, in which the
remnant collapses ${\sim}70\,\mathrm{ms}$ after merger, find that an
$\alpha\Omega$ dynamo in the remnant launches a jet and ${\simeq}0.08\,
M_\odot$ of neutron-rich ejecta, compatible with the afterglow of GRB
170817A (reviewed in Ref.~\citenum{Nakar:2019fza}) and with
AT2017gfo~\cite{Kiuchi:2026thl}.

\section{Post-merger GWs}\label{sec:postmerger}
\begin{figure}[t]
\begin{center}
\parbox{0.43\textwidth}{\centering
  \includegraphics[height=0.38\textwidth]{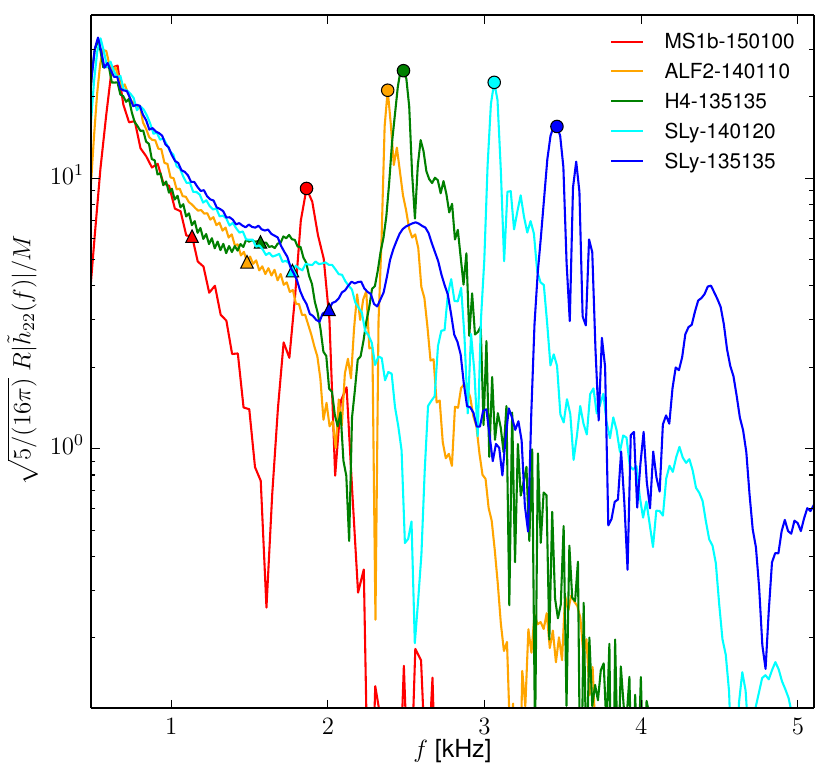}\\
  \footnotesize (a)}%
\hfill
\parbox{0.55\textwidth}{\centering
  \includegraphics[height=0.38\textwidth]{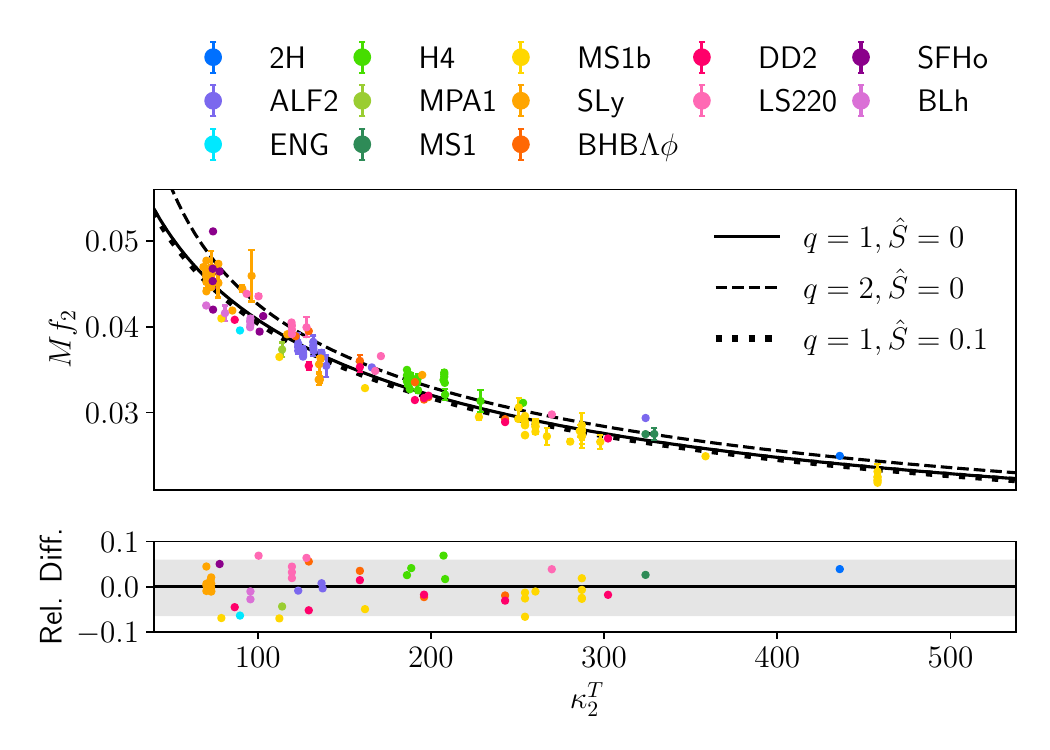}\\
  \footnotesize (b)}
\end{center}
\caption{(a) Spectra of the $(\ell,m)=(2,2)$ \ac{GW} strain for
representative binary \ac{NS} simulations, labeled by \ac{EOS} and
component masses (e.g., SLy-140120 has $1.40$ and $1.20\,M_\odot$).
Triangles mark the frequency at merger and circles the post-merger peak
$f_2$. Reprinted with permission from Ref.~\citenum{Bernuzzi:2015rla}:
S.~Bernuzzi, T.~Dietrich, and A.~Nagar, ``Modeling the complete
gravitational wave spectrum of neutron star mergers,'' Phys.\ Rev.\
Lett.\ \textbf{115}, 091101 (2015),
\protect\url{http://dx.doi.org/10.1103/PhysRevLett.115.091101}. Copyright 2015 by the American
Physical Society. (b) Mass-rescaled peak frequency $Mf_2$ as a function
of the tidal coupling constant $\kappa_2^T$ ($\kappa_2^T = 3\tilde\Lambda/16$
for equal-mass binaries) for the simulations of the CoRe database, colored
by \ac{EOS}. Black lines show fits for different mass ratios $q$ and
effective spins $\hat S$. The bottom panel shows the relative residuals;
the gray band is the 90\% credible region of the fit. Reproduced from
Ref.~\citenum{Gonzalez:2022mgo}: A.~Gonzalez et al., ``Second release of
the CoRe database of binary neutron star merger waveforms,'' Class.\
Quantum Grav.\ \textbf{40}, 085011 (2023),
\protect\url{http://dx.doi.org/10.1088/1361-6382/acc231}, under a CC BY 4.0 license.}
\label{fig:postmerger-spectrum}
\end{figure}

Binary \ac{NS} mergers that do not promptly collapse to a \ac{BH}
continue to emit \acp{GW} for tens of milliseconds, before the remnant
becomes approximately axisymmetric~\cite{Bernuzzi:2015opx}. This is the
most luminous phase of the binary evolution: the energy radiated in
\acp{GW} can be as large as $0.1\,M_\odot c^2$~\cite{Zappa:2017xba}. The
associated loss of angular momentum can drive hypermassive remnants to
collapse within tens of milliseconds
(Sec.~\ref{sec:embright-outcomes})~\cite{Shibata:2005xz}.  The \ac{GW}
signal is close to monochromatic, with a characteristic frequency $f_2
\simeq 2 f_{\rm rot}$, where $f_{\rm rot}$ is the rotation frequency of
the remnant~\cite{Bauswein:2011tp, Takami:2014zpa, Bernuzzi:2015rla}.
This frequency slowly drifts upward as the remnant
contracts~\cite{Hotokezaka:2013iia, Dietrich:2016hky}. Because $f_{\rm rot} \simeq
1$--$2$\,kHz, $f_2 \simeq 2$--$4$\,kHz, outside of the main sensitivity
window of ground-based \ac{GW} experiments. Indeed, searches for
high-frequency \acp{GW} following GW170817 only resulted in weakly
constraining upper limits~\cite{LIGOScientific:2017fdd}. This will
change with next-generation observatories, such as the Einstein Telescope
and Cosmic Explorer, which could detect the post-merger signal out to a
few hundred Mpc~\cite{Clark:2015zxa, Breschi:2022ens}. At post-merger
signal-to-noise ratios of ${\sim}7$--$10$, template-based analyses could
confidently detect the signal and measure $f_2$, to within
${\lesssim}100$\,Hz at the upper end of this
range~\cite{Breschi:2019srl, Breschi:2022ens}, while
morphology-independent analyses can reconstruct the signal and test its
consistency with the inspiral~\cite{Chatziioannou:2017ixj,
Wijngaarden:2022sah}. There are
additional features in the post-merger spectrum, including a beating
between the quadrupolar oscillation and the quasi-radial oscillation of
the remnant, which generates power at frequencies $f_2 \pm f_0$, where
$f_0 \sim 1$\,kHz is the quasi-radial frequency, but these are typically
damped within a few milliseconds~\cite{Stergioulas:2011gd,
Bauswein:2015yca, Rezzolla:2016nxn}. An exception is the $(\ell,m)=(2,1)$
mode arising from the one-armed instability, which can persist over long
times~\cite{Paschalidis:2015mla, Radice:2016gym, Espino:2023llj}.
However, this mode does not radiate along the rotation axis, so it is
invisible for face-on binaries. Overall, the most promising feature for
detection is the $f_2$ peak in the $(\ell,m)=(2,2)$ \ac{GW} spectrum
[Fig.~\ref{fig:postmerger-spectrum}(a)].

For this reason, much of the literature has focused on the measurement of
$f_2$~\cite{Clark:2015zxa, Chatziioannou:2017ixj, Breschi:2019srl,
Breschi:2022ens, Wijngaarden:2022sah} and on its
implications~\cite{Bauswein:2011tp, Prakash:2023afe, Huez:2025gja}.
Quasi-universal relations link this frequency to properties of the binary
before merger, such as the radius of a reference-mass
\ac{NS}~\cite{Bauswein:2011tp, Bauswein:2012ya}, the tidal deformability
of the binary~\cite{Bernuzzi:2015rla}
[Fig.~\ref{fig:postmerger-spectrum}(b)], or other properties of the
\ac{EOS}~\cite{Breschi:2021xrx}. While these relations are only
empirical, they can be understood from the fact that $f_2$ is set by the
angular momentum of the remnant, which is inherited from the orbit at
merger and is thus related to the radii of the \acp{NS} by Kepler's
law~\cite{Bernuzzi:2015rla, Radice:2020ddv}. Substantial deviations from
these quasi-universal relations are found only when the \ac{EOS} changes
abruptly at densities above those probed during the inspiral, for example
because of a phase transition to quark matter, which suddenly changes the
compactness and the moment of inertia of the
remnant~\cite{Sekiguchi:2011mc, Bauswein:2018bma, Most:2018eaw,
Weih:2019xvw, Blacker:2020nlq, Prakash:2021wpz}. Finite-temperature
effects~\cite{Raithel:2021hye, Raithel:2022orm, Fields:2023bhs,
Han:2025pho} and magnetic fields~\cite{Tsokaros:2024wgb} can also impact
$f_2$, but shifts comparable to those of phase transitions require
extreme thermal properties of the \ac{EOS} or extreme magnetic-field
strengths.

Overall, while the stated goal of post-merger \ac{GW}
measurements is to constrain the properties of dense matter at finite
temperature and away from $\beta$-equilibrium~\cite{Alford:2017rxf,
Most:2022yhe, Espino:2023dei}, measuring $f_2$ alone is not sufficient to
achieve this goal, because many physical effects are degenerate. It is
hoped that, with improvements in the theory modeling, it will be possible
to also relate other features of the post-merger signal, such as its
amplitude, its decay time, and its high-frequency content, to binary and
\ac{EOS} properties, and so break this degeneracy~\cite{Radice:2016rys,
Dhani:2023ijt}.

\section{Theory goals}\label{sec:questions}
Despite the lack of new multi-messenger events after GW170817, there has
been significant progress in our understanding of \ac{NS} mergers in the
last ten years, driven by improvements in the theory and modeling, and by
new observations, some of which have been summarized here. Looking
forward to the next ten years, I expect substantial progress on multiple
fronts.

On the $r$-process front, \ac{NS} mergers can account for the rapid
$r$-process enrichment that closely follows star formation only if most
of them occur within ${\lesssim}100\,\mathrm{Myr}$ of star formation, as
the delay-time distribution of observed Galactic binary \acp{NS}
suggests. Testing this requires measuring the redshift distribution of
\ac{NS} mergers, for which next-generation \ac{GW} detectors are
probably needed. In parallel, future observations and modeling should
quantify the diversity of kilonovae and nucleosynthetic yields from
mergers. Continued theory effort is also needed to better quantify the
potential of other $r$-process candidate sources: collapsars, \acp{AIC},
and magnetorotational supernovae.  Finally, the impact of neutrino
flavor transformation and \ac{GRMHD} turbulence should be studied to
construct the kind of robust theory predictions, with quantified errors,
needed to interpret upcoming observations and to connect them to
laboratory measurements of the masses and decay rates of neutron-rich
nuclei, for example at FRIB~\cite{Schatz:2022vzq}.

\ac{NS} mergers have long been thought to be the progenitors of short
\acp{GRB}, and GW170817/GRB 170817A confirmed this association.  However,
we still do not know if all binary mergers produce a \ac{GRB}.  Moreover,
it is still debated whether the central engine is always a \ac{BH}, or
whether a \ac{NS} remnant, either before collapsing or as a long-lived
magnetar, can also launch a \ac{GRB} jet despite the baryon loading from
its neutrino-driven wind. Whether some long \acp{GRB} also originate from
mergers is likewise debated; a coincident \ac{GW} detection in the coming
observing runs would settle the question.  There has been substantial
progress in the last few years towards the understanding of magnetic
field amplification through dynamo action and jet launching in \ac{NS}
mergers. On the theory side, ab initio simulations are still unable to
fully resolve the \ac{GRMHD} turbulence, while also covering all the
relevant dynamical timescales.  Observationally, we expect that many
merger-driven \acp{GRB} will have a \ac{GW} counterpart in the
next-generation \ac{GW} detector era (Einstein Telescope and Cosmic
Explorer). This will provide a unique opportunity to unveil the physical
processes powering these cosmic explosions.

On a shorter timescale, high-precision measurements of tidally
interacting \acp{NS}, enabled by planned upgrades to LIGO, Virgo, and
KAGRA, will make it possible to constrain the physics of strongly
interacting matter in a clean way, complementing constraints from
heavy-ion collisions~\cite{Sorensen:2023zkk, Lovato:2022vgq}.
Measurements of the frequency-dependent tidal response would constrain
the mechanical properties of dense matter, while measurements of
$g$-modes could reveal the internal compositional stratification of the
stars, for example probing phase transitions. Another binary \ac{NS}
merger at the distance of GW170817 would have a signal-to-noise ratio
${\sim}100$ when seen by LIGO at the planned O5 sensitivity, so these
measurements could come soon.  Unfortunately, our ability to measure such
effects is presently limited by the accuracy of waveform models, whose
tidal sector includes terms of formally higher order than those known for
the point-particle one, and of numerical relativity. The development of sufficiently
accurate numerical relativity calculations is therefore urgent. These
should also establish whether the nonlinear locking of $g$-mode
resonances predicted by perturbation theory occurs in nonlinear general
relativistic hydrodynamics.

Another urgent theory goal is to develop comprehensive catalogs to
connect binary properties to their expected kilonova counterpart, as a
function of the \ac{EOS} of \acp{NS}. A qualitative understanding of
which binaries are going to be \ac{EM} bright exists. However, a
quantitative map of how \ac{EM} brightness and color evolution depends on
binary parameters is only partly available, for equal-mass, non-spinning
binary \acp{NS} and for \ac{BH}--\ac{NS} binaries with spinning \acp{BH}
but non-spinning \acp{NS}. Extending these to the full parameter space
and formally quantifying the uncertainties from nuclear physics, atomic
physics, and radiative transfer are going to be essential to interpret
variations in kilonova properties for different binaries. A related
challenge is that the outflow properties from these systems only
asymptote over timescales of seconds after merger, much longer than the
majority of numerical relativity simulations.  Scale-bridging techniques,
such as the recently proposed time-dilation
method~\cite{Hopkins:2025nxt}, will be needed for systematic parameter
explorations.

Finally, the post-merger \ac{GW} signal from binary \ac{NS} coalescences
is a prime target for next-generation ground-based \ac{GW} observatories.
This signal offers us the opportunity to study matter in some of the most
extreme conditions since the early Universe. Thanks to intense theory
effort in the last ${\sim}20$ years, qualitative and quantitative models
for the post-merger signal now exist. However, while it is clear that the
post-merger \ac{GW} spectrum is sensitive to a number of microphysical
effects, we lack a sufficiently general theory to be able to say in a
definitive way what effective parameters of the dense-matter \ac{EOS} can
be robustly measured. In other words, there is no equivalent of the tidal
parameter $\tilde\Lambda$, which links well understood physical
properties of the \acp{NS} to the leading order matter effects in the
post-merger, while isolating the information not already contained in the
inspiral signal, such as the response of matter at finite temperature and
at densities above those probed before merger. It is hoped that, with the
growth in computational capabilities, and the availability of novel
data-driven techniques, such a quantity can also be identified for the
post-merger.

\section*{Acknowledgments}
I thank Dan Maoz, Ehud Nakar and Sebastiano Bernuzzi for comments on an
earlier draft of this manuscript. I acknowledge financial support from
the Solvay Institute who covered my participation in the conference.
Anthropic's Claude Opus 5.5 and Claude Sonnet 5.5 were used to assist in
the preparation of this review. I have written the first version of the
text, and reviewed and approved changes made by the LLMs.

\bibliographystyle{ws-procs961x669}
\bibliography{refs}

\end{document}